\documentclass[fleqn,10pt]{wlscirep}
\usepackage[utf8]{inputenc}
\usepackage[T1]{fontenc}
\usepackage{physics}
\usepackage{array}
\usepackage{float}
\usepackage{xr-hyper}

\title{Spatial Multiplexing for Scalable Parallel Inference on a Shared Photonic Processor}

\author[1,*]{Muhammad Waqar Iqbal}
\author[1]{Nicolas Marsal}
\author[1,*]{Damien Rontani}
\affil[1]{CentraleSup\'{e}lec, Universit\'{e} de Lorraine, LMOPS Laboratory, 57070 Metz, France}
\affil[*]{muhammad-waqar.iqbal@centralesupelec.fr -- damien.rontani@centralesupelec.fr}

\keywords{Photonic Computing, Parallel Inference, Spatial Multiplexing, Scattering Media, Machine Learning}

\begin{abstract}
	Scaling of computational capability without replicating the core processing hardware is one of the key challenges in machine-learning accelerators. Photonic processors can exploit several degrees of freedom for parallel computation, often by assigning streams to separately addressable channels. Supporting more streams can then require additional hardware for channel generation, routing, or detection.The proposed spatial multiplexing strategy encodes several independent inference streams in distinct regions of the transverse plane of the optical beam and jointly mixes them through multiple scattering. The resulting high-dimensional speckle intensity pattern is used to update a shared recurrent state through digital feedback. Task-specific linear readouts are then used to make predictions from the shared recurrent photonic representation. Proof-of-principle experiments demonstrate concurrent inference on up to 32 image streams, including a mixed workload spanning four image-classification datasets. Increasing the number of sampled features in the shared state substantially mitigates the decline in balanced accuracy as the number of concurrent streams increases. Thus, sharing a single optical transformation across concurrent inference workloads offers a route to higher computational density without replicating the optical processing core.Finally, the presented architecture opens a path toward multifunctional photonic processors that can take on new tasks by training new readouts on a single common optical core.	
\end{abstract}

\begin{document}
	
	\flushbottom
	\maketitle
	
	\thispagestyle{empty}
	
	\section*{Introduction}
	The rapid growth of AI introduces new requirements for hardware to achieve high throughput, low latency, and energy-efficient inference. Graphics Processing Units (GPUs) and Tensor Processing Units (TPUs) played an important role in modern machine-learning developments, yet further performance improvements and gains in their energy efficiency are limited by memory bandwidth, communication costs, and the distinction between memory and computation, typical of traditional computers \cite{jouppi_-datacenter_2017, horowitz_11_2014}.  AI inference systems often need to handle multiple input streams with different data rates and computational demands. As these workloads grow in scale and diversity, a central challenge for accelerator design is to increase the number of streams processed concurrently while meeting latency requirements and staying within practical limits on hardware footprint and power consumption \cite{nechipurenko2026photonic,zhang2026scaling}.
	
	Photonics-based computing presents a promising approach for reaching this goal, due to the unique characteristics of light, which include large bandwidth, low propagation latency, and multiple physical degrees of freedom. These include amplitude, phase, wavelength, polarization, and the temporal and spatial structure of the optical field, all of which can be used for computing and information representation \cite{indiveri_memory_2015,shastri_photonics_2021,lin2018all,cheng2024multimodal,zhang2025photonic}. This has enabled a wide range of optical neural networks and photonic processors implementing parallelism either in the spatial, temporal, spectral, or modal domain. In particular, multiplexing different optical degrees of freedom greatly increases computing density and throughput. On the other hand, such scaling usually requires distinguishing between different optical channels, modes, or computing units for different data streams. Thus, an important issue arises regarding how optical parallelism can be extended from ensembles of individually addressable channels to those in which multiple information streams share the same physical transformation and computational space. 
	
	In photonic neural networks, spectral multiplexing can encode the states of different network nodes on distinct optical frequencies \cite{kassa_towards_2018,akrout_parallel_2016,butschek2022photonic,li2023scalable}. Wavelength multiplexing can also carry separate input streams for concurrent tasks, as shown numerically with a silicon microring resonator \cite{castro2024multi} and experimentally in an all optical neural network \cite{aadhi2025scalable}. Similarly, both polarization and intensity dynamics have been used for parallel task processing in reservoir computing \cite{fang2023bidynamical}. Other developments include tens-of-task learning through photonic neuromorphic systems \cite{cheng2024photonic}, distribution of workloads across parallel optical cores in a photonic mixture-of-experts system \cite{liu2026photonic}, and the use of orthogonal orbital angular momentum (OAM) modes to encode inputs for simultaneous recognition tasks \cite{he2026orbital}. In summary, multiplexing is a promising strategy for implementing scalable photonic AI acceleration. However, in almost all of the approaches mentioned above, parallelism is achieved by associating information streams with distinct wavelengths, polarizations, modes, temporal channels, or processing cores. 
	
	The transverse spatial dimension in an optical field is another parallelism channel, endowed with particularly interesting features for computations in free space. Multiple input variables can be encoded simultaneously in different regions of a single optical aperture using broad-area semiconductor devices, spatial light modulators (SLMs), or digital micromirror devices (DMDs), without requiring additional wavelength channels or spectral routing. Spatial degree of freedom is employed in the existing photonic neural networks and AI accelerator using broad area devices \cite{porte2021complete}, multimode and speckle-based computing \cite{sunada_using_2020}, and large-scale scattering reservoir computers \cite{rafayelyan_large-scale_2020}. Spatial modulation has also been used to control the amplitude, phase, and polarization of scattered light \cite{ding2023spatial}. Repeated scattering in an optical cavity can map spatially encoded inputs nonlinearly into a speckle pattern, enabling data compression through a reduced set of speckle measurements \cite{xia2024nonlinear}. After scattering, optical contributions from different regions of the incident field interfere coherently, allowing a single speckle pattern to carry information from multiple spatially encoded inputs. Overlapping optical inputs have been multiplexed through a multimode fiber, with a trained deep neural network recovering the encoded information from the resulting speckle pattern~\cite{pan2024non}. It allows to think about a new approach for the scaling of computations based on sharing of the common complex optical transformation between spatially encoded streams.
	
	The proposed photonic processor implements a recurrent neural network (RNN) based on the reservoir computing (RC) paradigm, in which a non-linear dynamical system generates a high-dimensional physical state space. At the same time, learning occurs only by training linear readout units~\cite{jaeger_harnessing_2004,maass_real-time_2002}, while keeping the RNN parameters fixed. The use of this approach has led to photonic implementations employing various types of devices such as integrated circuits, semiconductor lasers, fiber delay lines, and scattering media~\cite{tanaka_recent_2019,yan2024emerging,vandoorne_experimental_2014,brunner2013parallel,larger2017high,dong2019optical,rafayelyan_large-scale_2020}. In this work, according to the RC principles, the processor will provide a physical mechanism for high-dimensional shared-feature generation.
	
	Based on this approach, we propose a spatially multiplexed photonic processor implementing a recurrent photonic neural network capable of performing multiple machine-learning tasks using a single optical transformation. These tasks can be either homogeneous or heterogeneous and are embedded at different spatial locations in the transverse plane of an input optical field.  A single disordered scattering medium coherently combines the spatially encoded inputs into a common speckle pattern. As a result, the individual data streams  jointly drive a shared high-dimensional photonic state. Task-specific linear readouts are trained independently for each stream to map this shared state to the outputs required by the corresponding task.
	
	We show experimentally simultaneous classification of up to $32$ distinct input data streams (here, images) in a single optical channel, comprising both homogeneous and heterogeneous task sets. In a systematic study, we characterize the trade-off between multiplexing density and the dimensionality of the common photonic state (or number of neurons in the PNN), and we observe that the performance loss due to task parallelization can be significantly mitigated by increasing the dimension of the common photonic state. Using our current experimental setup, the typical update rate of our PNN is around $1~\mathrm{kHz}$ while processing up to $32$ machine-learning tasks in parallel.
	
	\section*{Spatially multiplexed computation with a shared photonic substrate}\label{sec:exp_setup_architecture}
\begin{figure}[t!]
		\centering
		\includegraphics[width=1.00\linewidth]{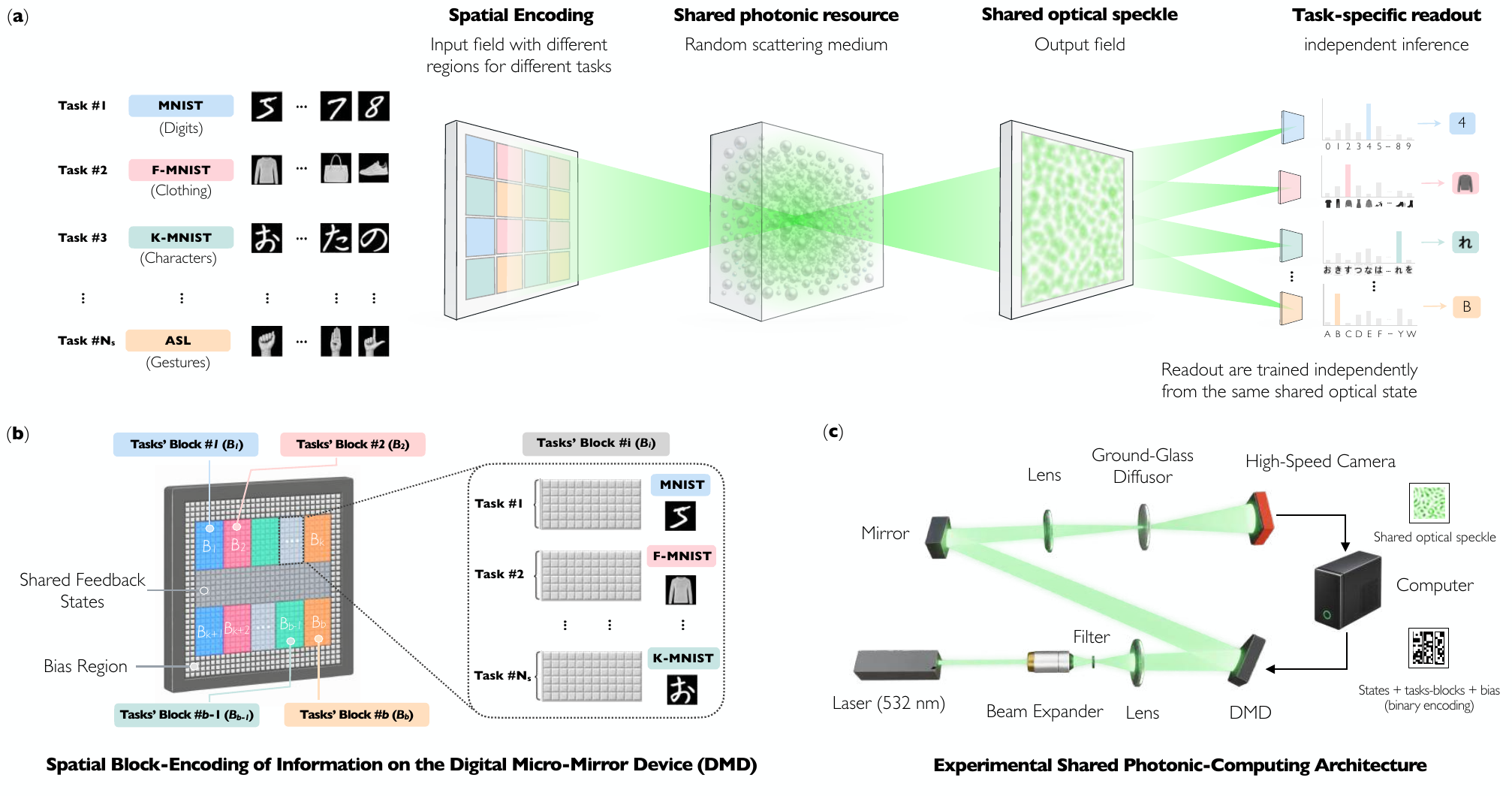}
		\caption{\textbf{Concept and experimental implementation of spatially multiplexed shared photonic computing.} (a) Independent input streams drawn from the MNIST, Fashion-MNIST, KMNIST and ASL datasets are spatially encoded within a common input field and jointly transformed by a random scattering medium. The resulting shared speckle state provides the features for independently trained, task-specific linear readouts. (b) Organization of the binary information on the digital micromirror device (DMD). Task-input patterns are assembled into tasks blocks ($B_i$) and replicated $b$ times across the aperture. The magnified block illustrates the constituent task regions; separate regions encode the shared feedback state and optical bias. (c) Experimental realization of the shared photonic processor. A spatially filtered and expanded $532$-nm laser beam illuminates the DMD. The modulated field is relayed through a ground-glass diffuser, and a high-speed camera records the resulting speckle intensities. A computer processes the measured response and binarize the updated feedback state together with the next task inputs and bias via basket encoding on the DMD, closing the optoelectronic feedback loop.}
		\label{Fig_1_SM_photonic_architecture}
	\end{figure}

	Figure~\ref{Fig_1_SM_photonic_architecture}(a) illustrates the architecture of the spatially multiplexed recurrent photonic processor. The DMD encodes each independently ordered input streams in distinct spatial regions of the incident optical field, and a single fixed scattering medium jointly transforms the resulting field. The optical contributions from all concurrent streams interfere to form a common speckle pattern. The measured speckle intensities are used to update a shared recurrent state, from which a high-dimensional feature representation is constructed. Finally, independently trained, task-specific linear readouts use this shared representation to make predictions for their respective streams.
	
	The spatial multiplexing scheme can accommodate different input modalities, including time series and multimedia streams, by representing their inputs as a sequences of spatial patterns on the DMD.  Here, image classification was chosen for the experimental demonstration because it provides well-defined targets and allows a common preprocessing pipeline and evaluation protocol to be used across homogeneous and heterogeneous workloads. In homogeneous workloads, all streams are drawn from the same dataset, with the sample order independently permuted for each stream. This configuration tests whether the processor can handle multiple concurrent image streams drawn from the same dataset while performing the same classification task for each stream. Heterogeneous workloads combine streams from different datasets to test whether a single processor can handle different classification problems concurrently. Figure~\ref{Fig_1_SM_photonic_architecture}(a) illustrates the heterogeneous configuration using four image-classification datasets, namely MNIST, Fashion-MNIST, K-MNIST, and Sign Language MNIST (ASL)~\cite{lecun1998gradient,xiao2017fashion,clanuwat2018deep,signlanguagemnist}. In both configurations, each stream has its own input sequence and corresponding labels, while all streams jointly drive the same recurrent photonic state. Each task-specific linear readout receives the same shared features and learns its own weights for combining them to predict the class label for its stream.
	
	Spatial modulation has been used to control the amplitude, phase, and polarization of scattered light~\cite{ding2023spatial} and to encode inputs in both amplitude and phase for optoelectronic reservoir computing~\cite{ding2024optoelectronic}. Multiple scattering in an optical cavity has also been used to generate nonlinear speckle features for data compression~\cite{xia2024nonlinear}. 	Figure~\ref{Fig_1_SM_photonic_architecture}(b) illustrates the spatial encoding scheme, in which the concurrent inputs, recurrent feedback state, and constant bias occupy separate regions of a single DMD frame.  In the present scheme, basket encoding converts the current input feature vector from each stream into a binary DMD pattern~\cite{dong2019optical,iqbal2026deep}. These patterns are placed in distinct spatial regions of a common input block, so that one block contains the current inputs from all concurrent streams. Identical copies of the block are tiled across part of the DMD aperture, increasing the spatial footprint of the encoded inputs while preserving the relative arrangement of the streams. Two separate regions of the frame encode the shared recurrent state from the previous update and a constant optical bias. All three components are displayed in each frame, forming a single spatial modulation pattern for the optical transformation. The allocation of micromirrors to these three regions is detailed in Supplementary Section S9.3.
	
	The spatially multiplexed photonic processor was implemented using the free-space optical setup as shown in Fig.~\ref{Fig_1_SM_photonic_architecture}(c). A spatially filtered and expanded beam from a continuous-wave laser operating at $532~\mathrm{nm}$ illuminates the DMD, which has $1920\times1080$ micromirrors. The spatially modulated field propagates through a ground-glass diffuser, and the scattered contributions from the input, feedback, and bias regions interfere coherently to form a common speckle field. A high-speed camera records an image of the speckle pattern, with pixel values that represent intensity variations across the speckle grains. The recorded intensities are proportional to the squared magnitude of the optical field at the sensor. The diffuser acts linearly on the optical field, so the nonlinear response arises from the camera’s intensity measurement. The recorded speckle image is sampled at $N_x$ spatial locations, with one optical feature extracted per location. At each location, the intensities of a $2\times2$ block of camera pixels are averaged to obtain one macro-pixel intensity.The minimum spacing between sampled locations is set by the correlation distance estimated from the two-dimensional autocorrelation of the speckle pattern, reducing spatial correlations between the sampled features. The intensity of each selected macro-pixel provides the optical response of one recurrent neuron of the PNN. The digital feedback loop applies a leaky echo-state update by combining these optical responses with the preceding shared state. The updated state is binarized by basket encoding and displayed in the recurrent feedback region of the next DMD frame alongside the next inputs and the constant bias, closing the optoelectronic feedback loop~\cite{rafayelyan_large-scale_2020}. See the \hyperref[sec:photonic_hardware_implementation]{Methods} section for details on speckle sampling and the state update.
	
	To use the recurrent dynamics for static image classification, each input image is converted into a short temporal sequence by dividing it into four strips and presenting their features over four successive updates. The recurrent state evolves as successive parts of the image are presented. At each update, the processor receives the corresponding strip features from all $N_s$ concurrent streams. The four successive shared states are concatenated into a single image-level feature vector, which each task-specific linear readout uses to classify the image in its own stream. Details of the \hyperref[sec:image_temporal_encoding]{temporal input encoding} and \hyperref[sec:task_specific_readouts]{readout construction and training} are given in the Methods section.
	
	The input, feedback, and bias regions occupy spatially distinct portions of the finite DMD aperture. The number of streams that can fit in a single frame therefore depends on how much area each stream occupies and how much is reserved for feedback and bias. Reducing the footprint of each input stream could make room for more streams within the same aperture. On the detection side, the number of optical features that can be sampled depends on the dimension of the recorded speckle image and the minimum spacing between sampled locations. In these experiments, the speckle pattern was recorded within a selected region of the camera sensor. To test how the sampled-state dimension affects balanced accuracy as concurrency increases, we compare configurations with a fixed total state dimension and configurations in which the state dimension increases with the number of streams. We first examine homogeneous workloads and then extend the investigations to heterogeneous workloads.
	
	\section*{Experimental Results and Discussion}\label{sec:Results_discussion}
	The first experiments test the scalability of parallel inference in the spatially multiplexed photonic processor using homogeneous workloads of independently ordered MNIST streams. To discriminate between the effects of multiplexing density and accessible state dimensionality, comparison between two resource-allocation strategies is performed. The configurations tested are (i) a fixed-resource configuration, where the total state dimension is held at $N_x=400$ sampled optical features regardless of the number of streams and (ii) a scaled-state configuration where the total state dimension ($N_x$) grows in proportion to the number of streams, with nominal allocations of $100$, $200$, $400$ or $800$ sampled features per stream ($N_{x | s}$). These nominal allocations determine the size of the shared state. See the \hyperref[sec:spatial_stream_encoding]{Methods} for the state-allocation definitions.
	
\begin{figure}[t!]
		\centering
		\includegraphics[width=1.0\linewidth]{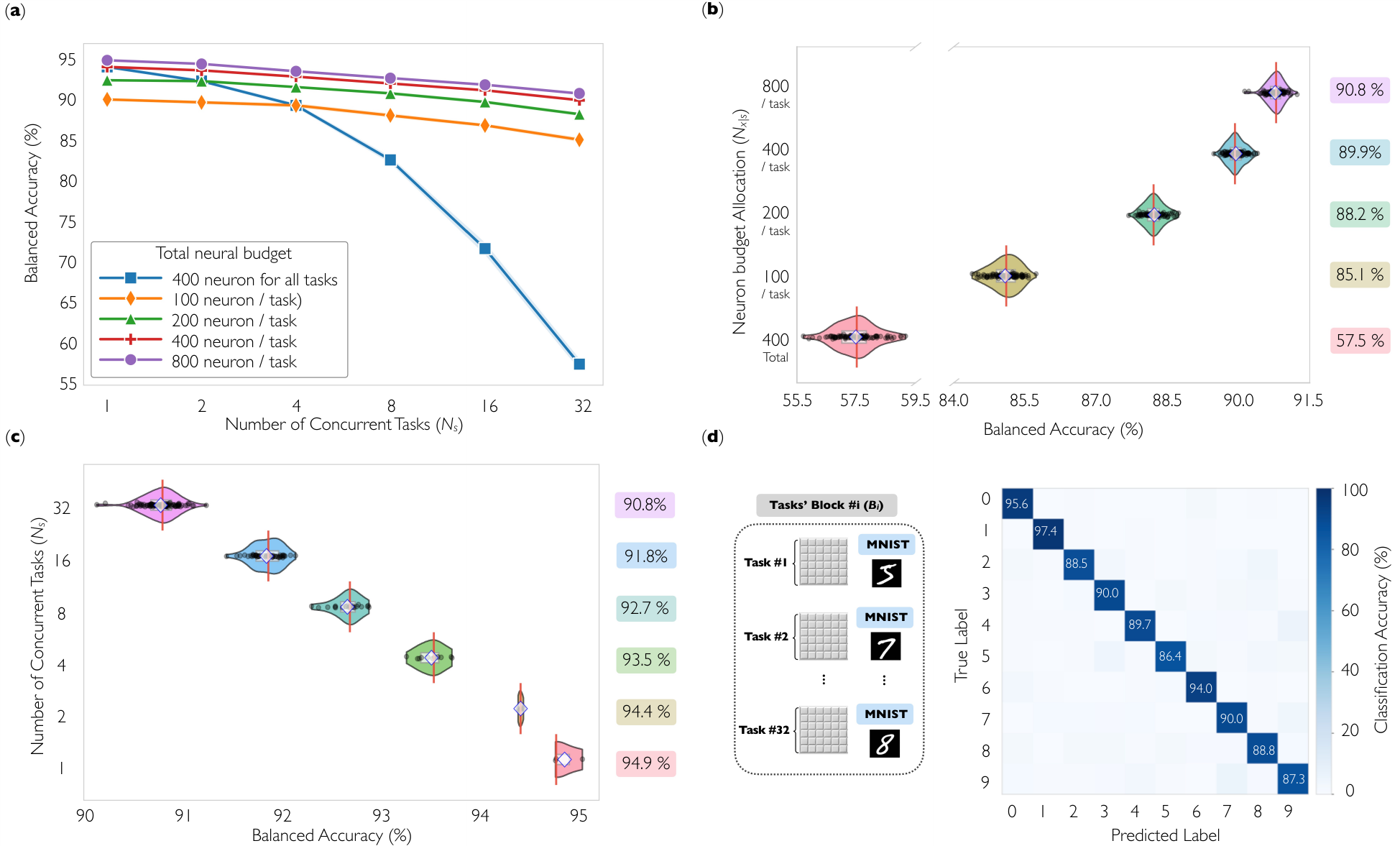}
		\caption{\textbf{Capacity-controlled scaling of a spatially multiplexed photonic processor.}
			(a) Mean balanced classification accuracy for 1--32 simultaneously multiplexed MNIST streams. A fixed total state of $N_x=400$ sampled features exhibits pronounced degradation with increasing stream count, whereas scaling the shared state using nominal allocations of 100, 200, 400 or 800 sampled features per stream progressively preserves classification performance. Shaded regions indicate the standard deviation across independent experiments.
		(b) Violin distributions of balanced classification accuracies for thirty-two simultaneously multiplexed streams as a function of state allocation. Increasing the allocation from a fixed total of 400 sampled features to nominal allocations of \(N_{x|s}=100,\ 200,\ 400,\) and \(800\) sampled features per stream increases the mean balanced accuracy from $57.5\%$ to $85.1\%$, $88.2\%$, $89.9\%$ and $90.8\%$, respectively, while narrowing the stream-to-stream variations.
		(c) Distribution of individual-stream performance as the number of concurrent MNIST streams increases, with a nominal allocation of 800 sampled features per stream. The mean balanced accuracy decreases gradually from $94.9\%$ for one stream to $90.8\%$ for thirty-two streams. In panels (b) and (c), white boxes span the inter-quartile range (25th to 75th percentiles), red vertical lines mark the median, and blue-outlined diamonds mark the mean balanced accuracy.
		(d) Mean confusion matrix obtained for thirty-two simultaneously multiplexed MNIST streams with a nominal allocation of 800 sampled features per stream, showing predominantly diagonal class responses.}
		\label{fig:results_homo_MNIST_SM_tasks}
	\end{figure}

	Figure~\ref{fig:results_homo_MNIST_SM_tasks} shows the capacity-controlled scaling behavior using concurrent MNIST streams. In Fig.~\ref{fig:results_homo_MNIST_SM_tasks}(a), with a fixed total state dimension of $N_x=400$ features, mean balanced accuracy falls from approximately $94\%$ for $N_s=1$ stream to $57.5\%$ for $N_s=32$ streams. However, nominal allocations of $N_{x|s}=200\text{--}800$ features per stream limit the decrease to approximately $4$ percentage points between $N_s=1$ and $N_s=32$ concurrent streams. This demonstrates that increasing the sampled-state dimensionality $N_x=N_{x|s}N_s$ largely preserves the single-stream balanced accuracy as the number of concurrent streams increases.
	
	A single empirical model describes the mean balanced accuracy under both state-allocation strategies as a function of the number of concurrent streams and the total sampled-state dimension. (See Fig. \ref{fig:results_homo_MNIST_SM_tasks}(a)). The following nonlinear scaling model empirically gives the mean balanced accuracy, 
	\begin{equation}
		\overline A(N_x,N_s) \approx  A_0+A_1\left(\frac{400 N_s}{N_x}\right)^{\alpha_1} + A_2(N_s^{\alpha_2}-1),
	\end{equation} 
	where $\overline A$ refers to the mean balanced accuracy, $N_s$ to the number of concurrent streams, and $N_x$ the total state dimensionality. A joint fit performed for the various allocations $N_{x|s}\in\{100,200,400,800\}$ neurons per stream and fixed budget leads to an approximately common model with regressed parameters $A_0 \approx 96.305$, $A_1 \approx -2.075$, $A_2\approx-2.393$ and $\alpha_1 \approx 0.815$ and $\alpha_2 \approx 0.304$. This model provides a good description of the experimental mean accuracies, with a pooled coefficient of determination ($R^2 \approx 0.997$) and individual coefficients (for each allocation strategy) ranging from $0.955$ to $0.997$. The fitting procedure and fit plots are provided in Supplementary Section S3. Nevertheless, the regression is based on only six distinct values for the number of concurrent streams ($N_s=1,2,4,8,16,32$) across the five allocation configurations. The fitted exponents should therefore be interpreted as empirical descriptors rather than as a universal scaling law. However, they support the view that the accessible representational capacity plays a significant role in parallel inference when using our shared photonic processor. 
	
	The empirical model uses power-law terms to describe the observed scaling of balanced accuracy under both state-allocation strategies. When the total state dimensionality ($N_x$) is fixed, increasing the number of concurrent streams leads to a noticeable reduction in classification accuracy. In contrast, scaling the sampled-state dimensionality in proportion to the workload ($N_x = N_{x|s}N_s$) substantially mitigates this degradation, although a residual accuracy penalty remains. These observations highlight the importance of the representational dimension $N_x$ for supporting parallel inference in our shared processor.
	
	Figure~\ref{fig:results_homo_MNIST_SM_tasks}(b) shows how balanced accuracy varies with the total shared-state dimension at a fixed concurrency of $N_s=32$ streams. With a constant total state space of $N_x=400$ sampled features, the average balanced accuracy is $57.5\%$. For nominal allocations of $N_{x|s}=100$, $200$, $400$ and $800$ sampled features per stream, the corresponding mean balanced accuracies increase to $85.1\%$, $88.2\%$, $89.9\%$ and $90.8\%$, respectively.
	
	The distributions in Fig.~\ref{fig:results_homo_MNIST_SM_tasks}(b) also show a narrower spread in balanced accuracy at larger shared-state dimensions. Specifically, with a fixed total state dimension of $N_x=400$, independent streams display a large dispersion in classification performance.  On the other hand, higher state allocations yield a narrower spread in balanced accuracy across streams. Thus, a larger state dimension not only increases the average classification performance, but also enhances uniformity of inference across the multiplexed streams.
	
	To analyze the scalability at a practical operating point, Fig.~\ref{fig:results_homo_MNIST_SM_tasks}(c) shows the balanced accuracy as the number of concurrent MNIST tasks increases, with a nominal allocation of $N_{x|s}=800$ sampled features per stream. The mean balanced accuracy drops gradually from $94.9\%$ at one task to $91.8\%$ at 16 tasks and $90.8\%$ at 32 tasks. This modest decrease of $4.1$ percentage points shows that the photonic processor can perform 32 concurrent inference tasks while retaining most of its single-stream balanced accuracy.
	
	The corresponding classification performance for individual digit classes is further illustrated in Fig.~\ref{fig:results_homo_MNIST_SM_tasks}(d). It shows the confusion matrix averaged over $N_s=32$ simultaneously multiplexed MNIST streams with a nominal allocation of $N_{x|s}=800$ sampled features per stream. Predictions are mostly concentrated along the main diagonal, with relatively few misclassifications between digit classes. This result confirms that the shared photonic state has sufficient expressivity to distinguish individual classes, even when many independent input streams are processed simultaneously. Supplementary Fig.~S2 shows the class-wise recall gains from state scaling and the variation in recall across the 32 MNIST streams.
	
	Taken together, these results highlight capacity-based scaling properties in our spatial multiplexing implementations. Although multiple independent streams share a single optical transformation, their classification accuracy depends strongly on the total sampled-state dimension relative to the number of concurrent streams. Our empirical scaling model accounts for the different performance trends observed when the total state dimension is held fixed or scaled in proportion to the number of streams. Increasing the number of sampled optical features expands the shared representation and helps preserve balanced accuracy at higher concurrency without replicating the optical processing hardware. This approach is distinctly different from temporal and spectral multiplexing approaches used in photonic neuromorphic systems~\cite{brunner2013parallel,duport2016virtualization,butschek2022photonic,nakajima2021scalable}.
	
	The homogeneous experiments confirm that the dimensionality $N_x$ of the shared photonic state is an important parameter in the design of spatially multiplexed computation. Additional homogeneous results for Fashion-MNIST, K-MNIST, and ASL are reported in Supplementary Fig.~S1. Previous photonic studies have explored lifelong and multimodal learning~\cite{cheng2024photonic,cheng2024multimodal} as well as concurrent inference~\cite{aadhi2025scalable,he2026orbital}. The complementary question examined here is whether the same shared-state architecture can support concurrent classification across different datasets.
	
\begin{figure}[t!]
		\centering
		\includegraphics[width=1.0\linewidth]{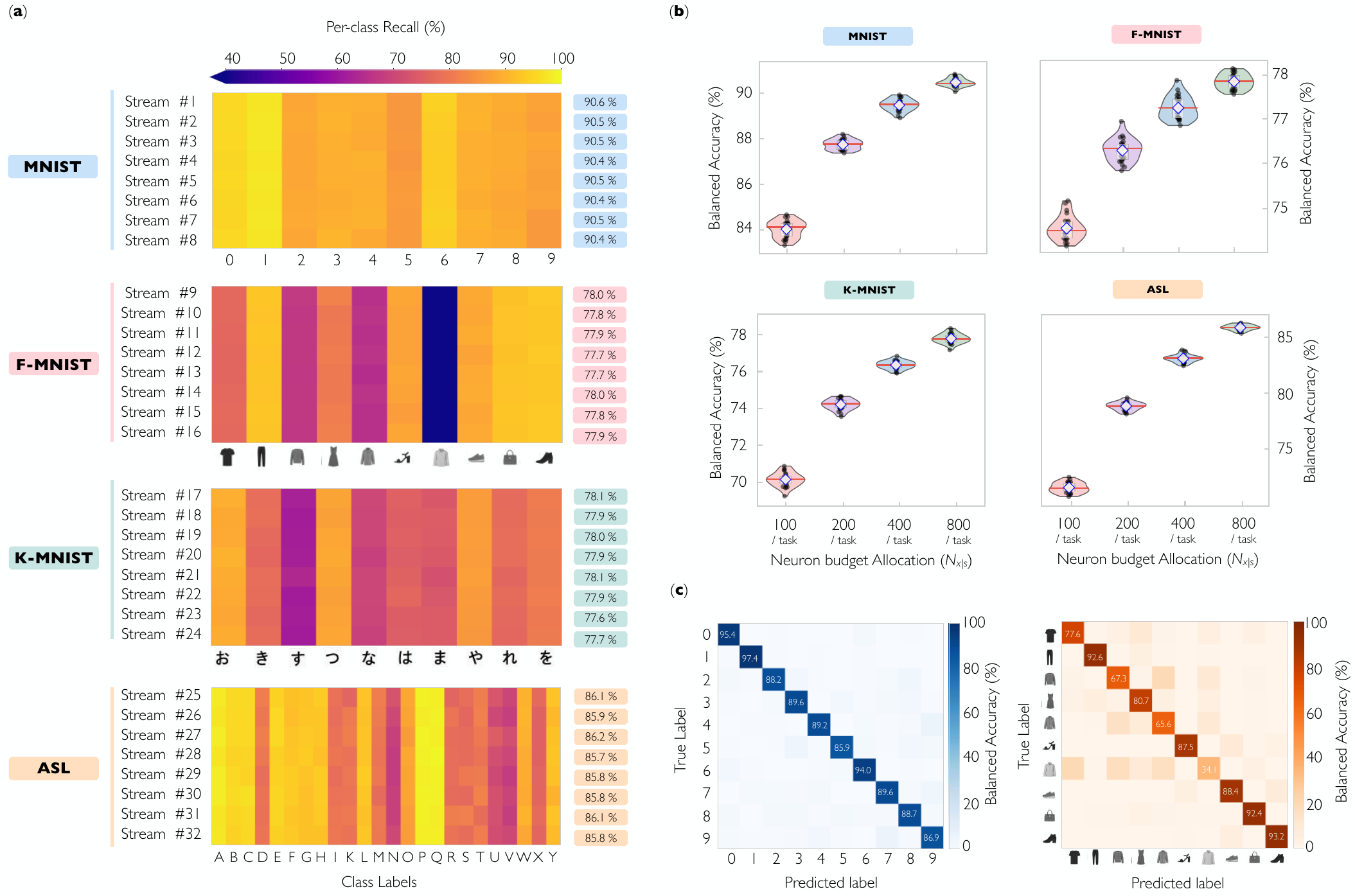}
		\caption{\textbf{Heterogeneous computation within a shared spatially multiplexed photonic processor.} Panels (a) and (c) correspond to the 32-stream heterogeneous configuration with a nominal allocation of $N_{x|s}=800$ sampled features per stream; panel (c) shows the MNIST confusion matrix in blue and the Fashion-MNIST confusion matrix in orange--red. (a) Per-class recall for $N_s=32$ simultaneously multiplexed streams, with eight streams from each of MNIST, Fashion-MNIST (F-MNIST), K-MNIST, and American Sign Language (ASL). The values shown alongside each row indicate the balanced classification accuracy of the corresponding stream. (b) Violin distributions of balanced classification accuracies for each dataset as the nominal allocation increases from $N_{x|s}=100$ to $800$ sampled features per stream. The response is task dependent: MNIST shows smaller gains at higher allocations, whereas K-MNIST and ASL show larger gains as additional shared-state features become available; Fashion-MNIST exhibits a smaller but consistent improvement. White boxes span the interquartile range (25th to 75th percentiles), red horizontal lines mark the median, and blue-outlined diamonds mark the mean balanced accuracy. The vertical axis ranges differ across datasets. (c) Mean confusion matrices for MNIST and Fashion-MNIST streams, showing class-wise error patterns during simultaneous heterogeneous processing. Together, the results demonstrate concurrent inference across different classification problems within a single shared optical state and show that the gains from increasing the shared-state dimension vary by dataset.}
		\label{fig:results_hetero_tasks}
	\end{figure}

	Figure~\ref{fig:results_hetero_tasks} shows heterogeneous spatial multiplexing of $N_s=32$ parallel streams drawn from four image-classification datasets. Eight parallel streams from each dataset are encoded simultaneously, jointly transformed by the same scattering medium, and drive a shared photonic state. Such a setting provides input variability and diverse classification problems for evaluating parallel inference on a shared photonic substrate beyond the homogeneous MNIST experiments shown in Fig.~\ref{fig:results_homo_MNIST_SM_tasks}.
	
	The per-class recall of the $N_s=32$ concurrently processed streams is shown in Fig.~\ref{fig:results_hetero_tasks}(a). Streams from the same dataset show similar class-wise recall patterns, and these patterns vary across datasets. Balanced accuracies range from $90.4\%$ to $90.6\%$ for MNIST, $77.7\%$ to $78.0\%$ for Fashion-MNIST, $77.6\%$ to $78.1\%$ for K-MNIST, and $85.7\%$ to $86.2\%$ for ASL. The narrow accuracy ranges within each dataset show that performance is consistent across its eight concurrent streams. The differences in balanced accuracy across datasets may reflect both how difficult their classes are to distinguish and how effectively the finite shared photonic state retains the information needed by each task-specific linear readout. To assess the effect of workload composition, Supplementary Fig.~S5 compares homogeneous and heterogeneous workloads at $N_s=32$ and matched shared-state dimensions.
	
	The dependence of heterogeneous workload performance on the shared-state dimension $N_x$ is highlighted in Fig.~\ref{fig:results_hetero_tasks}(b), where the nominal allocation increases from $N_{x|s}=100$ to $800$ sampled features per stream at a fixed concurrency of $N_s=32$ streams. ASL exhibits the largest gain in mean balanced accuracy, followed by K-MNIST and MNIST, whereas Fashion-MNIST shows a smaller but consistent improvement. Thus, at fixed concurrency, enlarging the shared state improves mean balanced accuracy across all four datasets, with gains that vary by dataset. Supplementary Fig.~S3 extends this comparison to different numbers of concurrent streams.
	
	The task-specific results suggest that the benefit of increasing the shared-state dimension $N_x$ may depend on both the input representation and the classification problem at hand. At higher nominal allocations $N_{x|s}$, the gains become smaller, indicating diminishing returns over the tested range. Further increases in shared-state dimensionality could be tested to determine whether they yield additional gains for heterogeneous workloads. Furthermore, the distributions in Fig.~\ref{fig:results_hetero_tasks}(b) show how balanced accuracy varies across the concurrent streams within each dataset. Although the absolute accuracy levels differ across datasets, the eight concurrent streams within each dataset show a relatively narrow spread at each tested allocation.

	Figure~\ref{fig:results_hetero_tasks}(c) shows the confusion matrices for MNIST and Fashion-MNIST. For MNIST dataset, predictions are concentrated along the main diagonal, consistent with the high balanced accuracy for this dataset. In comparison, Fashion-MNIST exhibits greater off-diagonal confusion among clothing classes, indicating greater difficulty in distinguishing some classes from the shared representation. The two matrices illustrate how class-wise error patterns differ across datasets during simultaneous processing. Supplementary Fig.~S4 shows how recall changes for individual classes in all four datasets relative to the fixed-state configuration.
	
	Together, Figs.~\ref{fig:results_homo_MNIST_SM_tasks} and~\ref{fig:results_hetero_tasks} identify the dimension of the sampled shared photonic state as a key design variable. In the case of homogeneous experiments, balanced accuracy falls sharply as more streams are processed with a fixed total state dimension. On the other hand, by increasing the shared state dimension in proportion to the number of streams results in a substantial reduction of this loss. Additionally, with 32 MNIST streams running concurrently, a larger shared state makes balanced accuracy more consistent across streams. Under heterogeneous spatial multiplexing, increasing the shared-state dimension improves mean balanced accuracy across all four datasets. In the 32-stream comparison at matched state dimensions, the observed differences in balanced accuracy between homogeneous and heterogeneous workloads are smaller than the gains obtained by enlarging the shared state dimension (see Supplementary Fig.~S5). Within the tested conditions, the size of the shared state therefore has a greater observed effect on accuracy than the composition of the workload.
	
	Scaling the shared state in proportion to the number of concurrent streams helps preserve balanced accuracy, with some datasets retaining more of their accuracy than others. At a nominal allocation of $800$ sampled features per stream, increasing concurrency from $4$ to $32$ streams reduces mean balanced accuracy by $2.7$ percentage points for MNIST and $11.5$ percentage points for ASL (see Supplementary Fig.~S3). Thus, the same nominal allocation can preserve different levels of accuracy for tasks running on the same processor. The optical transformation remains fixed, and each independently trained linear readout uses the full shared representation. Enlarging the shared state therefore gives every readout access to more features, with benefits that vary across classification problems. For designing a multifunctional photonic processor, the choice of shared-state dimension depends on both the workload composition and the number of streams processed concurrently. The aim is to select a common state dimension that meets the accuracy targets for all datasets in the workload at the intended stream count. At that stream count, the measured scaling curves can help identify the smallest tested state dimension that meets all tasks target performance level. The same optical core can then be configured for the chosen mix of tasks using that shared-state dimension and a separately trained linear readout for each stream.
	
	\section*{Conclusion}\label{sec:conclusion}
	The spatial multiplexing experiments demonstrated concurrent image classification of up to $32$ streams consisting of both homogeneous  and heterogeneous workloads spanning four different datasets. These  concurrent streams are encoded by the DMD on distinct regions of the incident optical field, alongside the previous photonic recurrent state and a constant bias. A common fixed scattering medium jointly transformed these optical contributions, and the measured speckle pattern intensities were used to update a common recurrent state through a digital optoelectronic feedback loop. Each independently trained linear readout  used the common shared representation to predict class labels for its own stream. These results show that one recurrent photonic state can retain enough distinctive information to support several classification problems at once.
	
	The key feature of our approach is that parallel inference is achieved without having to assign a separate physical processing channel or recurrent network to each individual task. Rather than having separate computations going on in separate wavelengths, optical modes or independent processing cores we use spatially multiplexed streams which all operate within a common high dimensional recurrent representation. Our scaling experiments show that the accuracy penalty associated with sharing this representation can be greatly reduced by increasing the dimensionality of the representation, though a small penalty remains at higher concurrency. This demonstrates that shared state spatial multiplexing is a viable approach to scaling photonic neural network inference via the reuse of computation rather than the replication of physical processing units.
	
	Our scaling experiments show that the dimension of the shared photonic state is the key parameter governing classification accuracy as concurrency increases. For a fixed state budget there's a very substantial drop in performance as you start to multiplex more streams, whereas increasing the number of sampled optical features has a huge positive impact on classification accuracy (we see very significant gains even with 32 streams). The comparison between homogeneous and heterogeneous workloads also shows that within the range of conditions we've looked at the available state dimensionality has a much greater effect on performance than the nature of the workload. There is still a residual accuracy penalty at higher concurrency and the size of that penalty is workload dependent. The bottom line is that the dimension of the shared state has to be matched to the representational requirements of the concurrent workload.
    
    These results give a practical design rule for multifunctional photonic neural networks: the dimensionality of the shared state should be chosen to match the representational demands of the concurrent workload. Rather than simply increasing the number of parallel streams, you can instead trade off shared-state dimensionality against classification accuracy whilst still maintaining independently trained task-specific readouts. This provides a solid basis for the design of workload-aware photonic processors that can support a range of inference tasks on a common recurrent processing substrate.

	\section*{Methods}
	\vspace{0.15cm}
    \subsection*{Machine Learning Model: Reservoir Computing}
    In reservoir computing (RC), a recurrent neural network with fixed internal parameters maps the input sequence to a sequence of reservoir states. Only the readout weights are trained to map the resulting features to the task outputs. A leaky echo-state formulation describes the shared recurrent dynamics of the photonic processor~\cite{jaeger2001echo}. At the $k$th state update, the vector $\mathbf{x}_k\in\mathbb{R}^{N_x}$ denotes the current shared state, with $N_x$ features. At each update, the digital feedback loop combines the previous shared state with the newly measured optical response to form the next state. The leaky echo-state model expresses this update as
    \begin{equation}
        \mathbf{x}_{k+1}
        = (1-\alpha)\,\mathbf{x}_k
        + \alpha\,f\!\left(W_{\mathrm{res}}\mathbf{x}_k
        + W_{\mathrm{in}}\mathbf{u}_{k+1}+\mathbf{b}\right),
        \label{eq:esn_state_update}
    \end{equation}
    where $\alpha\in(0,1]$ is the leak parameter, which sets the weight of the new nonlinear response, while $1-\alpha$ sets the weight of the previous state. The vector $\mathbf{u}_{k+1}\in\mathbb{R}^{N_u}$ denotes the input at update $k+1$, $\mathbf{b}$ is a constant bias, and $f(\cdot)$ is the nonlinear activation function. The fixed matrices $W_{\mathrm{in}}\in\mathbb{R}^{N_x\times N_u}$ and $W_{\mathrm{res}}\in\mathbb{R}^{N_x\times N_x}$ describe the input and recurrent transformations in the model. In the photonic implementation, the current inputs and the preceding state are encoded in separate regions of the same DMD frame. Light from the input, feedback, and bias regions of the DMD is scattered by the same ground-glass diffuser. The scattered fields interfere coherently to form a common speckle field. The measured speckle intensities provide the new response for the digital leaky update.
    
    In the generic reservoir model, a linear readout maps the state $\mathbf{x}_k$ to an output vector $\mathbf{y}_k\in\mathbb{R}^{C}$ according to
    \begin{equation}
        \mathbf{y}_k = W_{\mathrm{out}}\mathbf{x}_k,
        \label{eq:esn_readout}
    \end{equation}
    where $W_{\mathrm{out}}\in\mathbb{R}^{C\times N_x}$ is the trainable readout matrix and $C$ is the number of output classes. In the image-classification experiments, each image is presented as four successive inputs, as described in the subsection on \hyperref[sec:image_temporal_encoding]{image preprocessing and temporal encoding}. The four resulting states are concatenated into a single image-level feature vector for classification, as detailed in the subsection on \hyperref[sec:task_specific_readouts]{readout training}.
	
	\subsection*{Image preprocessing and temporal input encoding}
	\phantomsection
	\label{sec:image_temporal_encoding}
	Images from MNIST, Fashion-MNIST, K-MNIST and Sign Language MNIST (ASL) datasets were converted into a common spatiotemporal input representation. All the images in these datasets are grayscale with dimensions of $28\times28$ pixels. For each dataset, the experimental partitions contained $50{,}000$ training, $10{,}000$ validation and $10{,}000$ test samples. The standard MNIST and Fashion-MNIST test sets were retained, whereas K-MNIST and ASL were repartitioned using class-stratified sampling. ASL additionally required resampling with replacement within each partition (see Supplementary Section~S7).
	
	To generate temporal input sequences, each image was divided into four non-overlapping $28\times7$-pixel vertical strips, from which histogram-of-oriented-gradients (HOG) descriptors were extracted~\cite{dalal2005histograms}. For each dataset, feature standardization and principal component analysis (PCA) were fitted exclusively on training data and subsequently applied to the validation and test partitions. Each strip was represented by $25$ principal components, yielding a sequence of four $25$-dimensional input vectors per image. An all-zero input vector was inserted between successive images to reduce the influence of the preceding image on the reservoir response to the next image.
	
	Independent input streams were generated by permutating the sample order separately within each dataset and data partition while preserving image--label correspondence. Each input vector was independently rescaled to $[0,1]$ and converted into a $25\times10$ binary pattern for DMD modulation using a $10$-bit binarized basket-encoding scheme~\cite{dong2019optical,iqbal2026deep}. The patterns of concurrent streams were spatially multiplexed within the same DMD frame, as described in the \hyperref[sec:spatial_stream_encoding]{next subsection}.
	
	\subsection*{Spatial encoding of multiplexed task streams}
	\phantomsection
	\label{sec:spatial_stream_encoding}
	The binary input patterns of the concurrent data streams are assembled into a common spatial block (so called Task block $B_i$) containing their respective encoding regions. This block is replicated (or tiled) across the DMD aperture to increase the encoded optical footprint without introducing additional independent streams. Separate regions are reserved for the shared recurrent dynamical state and a constant optical bias. Each DMD frame therefore jointly encoded all active input data streams, the preceding recurrent state and the bias.
	
	Let $N_s$ denote the number of concurrent streams and $N_{x|s}$ the nominal number of sampled features per stream. The total shared-state dimension $N_x$ is determined for the two configurations as follows:
	\begin{equation}
		N_x=
		\begin{cases}
			400, & \text{fixed-budget configuration},\\
			N_{x|s}N_s, & \text{scaled-budget configuration}.
		\end{cases}
	\end{equation}
	Each sampled optical feature was treated as one reservoir neuron and all task-specific readouts used the same shared representation.The corresponding DMD mirror allocations and spatial packing constraints are detailed in the Supplementary section~S9.3.
	
	\subsection*{Experimental implementation of the spatially multiplexed photonic processor}
	\phantomsection
	\label{sec:photonic_hardware_implementation}
	The processor uses a continuous-wave $532$-nm laser illuminating a binary digital micromirror device (DMD; ViALUX V-9502c, $1920 \times 1080$ micromirrors, $10.8$ $\mu$m pitch). Basket encoding converts the concurrent inputs and recurrent state into binary patterns, which are displayed in separate DMD regions alongside a constant bias pattern. The modulated field is focused onto a ground-glass diffuser using a lens with a focal length of approximately $150$ mm. The resulting speckle intensities are recorded by a XIMEA CB019MG-LX-X8G3 global-shutter CMOS camera over a $500 \times 512$-pixel region of interest with a $250$ $\mu$s exposure. All streams thus share the same optical transformation and acquisition hardware.
	
	To reduce data-transfer overhead, binary DMD patterns are transferred in batches to the on-board memory and streamed using the ALP controller. The operating rate is determined by DMD modulation, camera acquisition, electronic state processing and recurrent feedback. Under the acquisition conditions used here, the processor can reach approximately $1,000$ recurrent-state updates per second, each processing all concurrent streams. The corresponding aggregate stream-update rate is different from the throughput of complete image classifications.
	
	Multiple scattering via ground glass diffuser coherently mixes the contributions from the multiplexed inputs, recurrent state and bias into a common speckle field. While optical propagation is linear, square-law intensity detection at the camera frame acquisition provides the nonlinearity required for the PNN. The resulting optical response is expressed as
	\begin{equation}
		\mathbf{s}_{k+1}=
		\mathcal{F}_{\mathrm{opt}}
		(\mathbf{u}_{k+1},\mathbf{x}_k,\mathbf{b}),
	\end{equation}
	where $\mathbf{u}_{k+1}$ represents the concurrent input streams, $\mathbf{x}_k$ the recurrent state and $\mathbf{b}$ the bias. The operator $\mathcal{F}_{\mathrm{opt}}$ represents the combined effect of DMD modulation, optical scattering, and detection of the resulting speckle intensity. The camera pixels are grouped into non-overlapping $2\times2$ blocks (macro-pixels), and the intensity is averaged within each block. Of these mean intensities, $N_x$ features are selected to form the shared optical response,
	\begin{equation}
		\mathbf{s}_k=
		\left[
		I_k^{(1)},I_k^{(2)},\ldots,
		I_k^{(N_x)}
		\right]^{\mathrm T},
	\end{equation}
	where $I_k^{(j)}$ denotes the intensity of the $j$-th sampled macro-pixel at update $k$, after dark-pixel subtraction and normalization by the full camera scale. Recurrence is implemented through a digital optoelectronic feedback loop according to
	\begin{equation}
		\mathbf{x}_{k+1}
		=(1-\alpha)\mathbf{x}_k+\alpha\mathbf{s}_{k+1},
	\end{equation}
	with a fixed leak parameter $\alpha=0.4$. The updated state is encoded in the feedback region of the subsequent DMD frame alongside the next multiplexed inputs and bias. All streams therefore share the same recurrent dynamics, while task specificity is introduced through independently trained readouts.
	
	\subsection*{Task-specific readout training from the shared photonic representation}
	\phantomsection
	\label{sec:task_specific_readouts}
	For each input frame, three acquisitions of the optical response were averaged to improve the signal-to-noise ratio in the recorded shared high dimensional photonic states. Independently trained linear readouts used the resulting shared representation to obtain a prediction for each stream. Each image in a stream is presented through four successive optical input frames, one for each HOG-derived segment. The four resulting recurrent states are concatenated to form an image-level feature vector:
	\begin{equation}
		\mathbf{z}_k =
		\begin{bmatrix}
			\mathbf{x}_{k-3}^{\mathrm T} &
			\mathbf{x}_{k-2}^{\mathrm T} &
			\mathbf{x}_{k-1}^{\mathrm T} &
			\mathbf{x}_{k}^{\mathrm T}
		\end{bmatrix}^{\mathrm T}
		\in \mathbb{R}^{D},
	\end{equation}
	Here, $k$ denotes the final recurrent update associated with the image, and $D=4N_x$. Thus, $N_x=400$ gives $D=1{,}600$; at $N_s=32$, allocations of $N_{x\mid s}=100$, $200$, $400$ and $800$ features per stream give $D=12{,}800$, $25{,}600$, $51{,}200$ and $102{,}400$, respectively. Let $\mathbf{Z}\in\mathbb{R}^{D\times M}$ contain the shared image-level feature vectors for $M$ image presentations, and let $\mathbf{T}^{(\ell)}\in\mathbb{R}^{C_\ell\times M}$ contain the corresponding one-hot class labels for stream $\ell$, where $C_\ell$ is the number of classes in that stream's task. Each stream's independently trained readout uses all $D$ features of the shared representation:	
	\begin{equation}
		\widehat{\mathbf{y}}^{(\ell)}_k
		= W_{\mathrm{out}}^{(\ell)}\mathbf{z}_k,
		\qquad
		W_{\mathrm{out}}^{(\ell)}\in\mathbb{R}^{C_\ell\times D},
	\end{equation}
	Stacking the readout matrices gives the predictions for all concurrent streams:
	\begin{equation}
		\widehat{\mathbf y}_k =
		\left[
		\begin{array}{c}
			W_{\mathrm{out}}^{(1)} \\ \hline
			\vdots \\ \hline
			W_{\mathrm{out}}^{(N_s)}
		\end{array}
		\right]\mathbf z_k.
	\end{equation}
	The readout weights for each stream were determined independently by ridge regression,
	\begin{equation}
		\min_{W\in\mathbb{R}^{C_\ell\times D}}
		\left\|\mathbf{T}^{(\ell)}-W\mathbf{Z}\right\|_{\mathrm{F}}^2
		+\lambda_\ell\|W\|_{\mathrm{F}}^2,
	\end{equation}
	whose analytical solution is
	\begin{equation}
		W_{\mathrm{out}}^{(\ell)}
		=\mathbf{T}^{(\ell)}\mathbf{Z}^{\mathrm{T}}
		\left(\mathbf{Z}\mathbf{Z}^{\mathrm{T}}+\lambda_\ell\mathbf{I}\right)^{-1}.
		\label{eq:ridge_solution}
	\end{equation}
	
	In practice, the associated normal equations were solved iteratively using Jacobi-preconditioned conjugate gradients, with batched matrix--vector products to prevent the explicit construction of the Gram matrix. The weights were initialized to zero, and no additional readout intercept was fitted. The iteration count was selected by validation, so the implemented readout is an early-stopped approximation to the exact ridge solution.
	
	For each stream, Bayesian optimization searched the ridge parameter $\lambda_\ell$. For each candidate value, validation accuracy at successive conjugate-gradient checkpoints determined the stopping iteration. The parameter--iteration pair with the highest validation accuracy was retained. This selection used $10,000$ validation samples separate from the $50,000$ training samples and did not use the test partition. Following optimization, each readout was retrained on the combined $60,000$ training and validation samples using the selected hyperparameters and evaluated on an independent test set of 10,000 samples.
	
	\section*{Acknowledgments}
	This work was supported financially by the Conseil of R\'{e}gion Grand-Est,  and by the European Office of Aerospace Research and Development (EOARD) and AirForce Office for Scientific Research (AFOSR) via Grant FA8655-22-1-7031. This work was performed in part using computational resources from the “Ruche M\'{e}socentre” computing center of Universit\'{e} Paris-Saclay, CentraleSup\'{e}lec and Ecole Normale Sup\'{e}rieure Paris-Saclay supported by CNRS and R\'{e}gion Ile-de-France.
	
	\section*{Author contributions statement}
	D.R. and N.M. contributed to the initial conception and scientific direction of the study, while all authors contributed to refining and finalizing the overall research concept. D.R. and N.M. supervised the project and contributed to its management. All the authors designed the experimental setup. D.R. and M.W.I. co-developed the spatial-multiplexing encoding and decoding strategy. M.W.I. led the implementation of the photonic processor, including the hardware-control and data-acquisition software, Jacobi-preconditioned conjugate-gradient readout method, experiments, data analysis and visualization. D.R. contributed to the readout formulation, data analysis, visualization and interpretation, manuscript editing. M.W.I. prepared the initial manuscript and led the subsequent revisions. All authors reviewed the manuscript and provided feedback.
	
	\bibliography{Bibliography}

\begin{thebibliography}{10}
\urlstyle{rm}
\expandafter\ifx\csname url\endcsname\relax
  \def\url#1{\texttt{#1}}\fi
\expandafter\ifx\csname urlprefix\endcsname\relax\def\urlprefix{URL }\fi
\expandafter\ifx\csname doiprefix\endcsname\relax\def\doiprefix{DOI: }\fi
\providecommand{\bibinfo}[2]{#2}
\providecommand{\eprint}[2][]{\url{#2}}

\bibitem{jouppi_-datacenter_2017}
\bibinfo{author}{Jouppi, N.~P.} \emph{et~al.}
\newblock \bibinfo{title}{In-{Datacenter} {Performance} {Analysis} of a
  {Tensor} {Processing} {Unit}}.
\newblock In \emph{\bibinfo{booktitle}{Proceedings of the 44th {Annual}
  {International} {Symposium} on {Computer} {Architecture}}}, {ISCA} '17,
  \bibinfo{pages}{1--12}, \doiprefix\url{10.1145/3079856.3080246}
  (\bibinfo{publisher}{Association for Computing Machinery},
  \bibinfo{address}{New York, NY, USA}, \bibinfo{year}{2017}).

\bibitem{horowitz_11_2014}
\bibinfo{author}{Horowitz, M.}
\newblock \bibinfo{title}{1.1 {Computing}'s energy problem (and what we can do
  about it)}.
\newblock In \emph{\bibinfo{booktitle}{2014 {IEEE} {International}
  {Solid}-{State} {Circuits} {Conference} {Digest} of {Technical} {Papers}
  ({ISSCC})}}, \bibinfo{pages}{10--14},
  \doiprefix\url{10.1109/ISSCC.2014.6757323} (\bibinfo{year}{2014}).
\newblock \bibinfo{note}{ISSN: 2376-8606}.

\bibitem{nechipurenko2026photonic}
\bibinfo{author}{Nechipurenko, D.}, \bibinfo{author}{Gautam, A.} \&
  \bibinfo{author}{Shcherbakov, M.~R.}
\newblock \bibinfo{journal}{\bibinfo{title}{Photonic accelerators for ai across
  cloud and edge platforms}}.
\newblock {\emph{\JournalTitle{Nature Photonics}}} \bibinfo{pages}{1--8}
  (\bibinfo{year}{2026}).

\bibitem{zhang2026scaling}
\bibinfo{author}{Zhang, H.} \emph{et~al.}
\newblock \bibinfo{journal}{\bibinfo{title}{Scaling strategies for photonic
  neural networks}}.
\newblock {\emph{\JournalTitle{Nature Reviews Physics}}} \bibinfo{pages}{1--20}
  (\bibinfo{year}{2026}).

\bibitem{indiveri_memory_2015}
\bibinfo{author}{Indiveri, G.} \& \bibinfo{author}{Liu, S.-C.}
\newblock \bibinfo{journal}{\bibinfo{title}{Memory and {Information}
  {Processing} in {Neuromorphic} {Systems}}}.
\newblock {\emph{\JournalTitle{Proceedings of the IEEE}}}
  \textbf{\bibinfo{volume}{103}}, \bibinfo{pages}{1379--1397},
  \doiprefix\url{10.1109/JPROC.2015.2444094} (\bibinfo{year}{2015}).

\bibitem{shastri_photonics_2021}
\bibinfo{author}{Shastri, B.~J.} \emph{et~al.}
\newblock \bibinfo{journal}{\bibinfo{title}{Photonics for artificial
  intelligence and neuromorphic computing}}.
\newblock {\emph{\JournalTitle{Nature Photonics}}}
  \textbf{\bibinfo{volume}{15}}, \bibinfo{pages}{102--114},
  \doiprefix\url{10.1038/s41566-020-00754-y} (\bibinfo{year}{2021}).
\newblock \bibinfo{note}{Publisher: Nature Publishing Group}.

\bibitem{lin2018all}
\bibinfo{author}{Lin, X.} \emph{et~al.}
\newblock \bibinfo{journal}{\bibinfo{title}{All-optical machine learning using
  diffractive deep neural networks}}.
\newblock {\emph{\JournalTitle{Science}}} \textbf{\bibinfo{volume}{361}},
  \bibinfo{pages}{1004--1008} (\bibinfo{year}{2018}).

\bibitem{cheng2024multimodal}
\bibinfo{author}{Cheng, J.} \emph{et~al.}
\newblock \bibinfo{journal}{\bibinfo{title}{Multimodal deep learning using
  on-chip diffractive optics with in situ training capability}}.
\newblock {\emph{\JournalTitle{Nature Communications}}}
  \textbf{\bibinfo{volume}{15}}, \bibinfo{pages}{6189} (\bibinfo{year}{2024}).

\bibitem{zhang2025photonic}
\bibinfo{author}{Zhang, S.} \emph{et~al.}
\newblock \bibinfo{journal}{\bibinfo{title}{Photonic edge intelligence chip for
  multi-modal sensing, inference and learning}}.
\newblock {\emph{\JournalTitle{Nature Communications}}}
  \textbf{\bibinfo{volume}{16}}, \bibinfo{pages}{10136} (\bibinfo{year}{2025}).

\bibitem{kassa_towards_2018}
\bibinfo{author}{Kassa, W.}, \bibinfo{author}{Dimitriadou, E.},
  \bibinfo{author}{Haelterman, M.}, \bibinfo{author}{Massar, S.} \&
  \bibinfo{author}{Bente, E.}
\newblock \bibinfo{title}{Towards integrated parallel photonic reservoir
  computing based on frequency multiplexing}.
\newblock In \emph{\bibinfo{booktitle}{Neuro-inspired {Photonic} {Computing}}},
  vol. \bibinfo{volume}{10689}, \bibinfo{pages}{1068903},
  \doiprefix\url{10.1117/12.2306176} (\bibinfo{publisher}{SPIE},
  \bibinfo{year}{2018}).

\bibitem{akrout_parallel_2016}
\bibinfo{author}{Akrout, A.} \emph{et~al.}
\newblock \bibinfo{title}{Parallel photonic reservoir computing using frequency
  multiplexing of neurons}, \doiprefix\url{10.48550/arXiv.1612.08606}
  (\bibinfo{year}{2016}).
\newblock \bibinfo{note}{ArXiv:1612.08606 [cs]}.

\bibitem{butschek2022photonic}
\bibinfo{author}{Butschek, L.} \emph{et~al.}
\newblock \bibinfo{journal}{\bibinfo{title}{Photonic reservoir computer based
  on frequency multiplexing}}.
\newblock {\emph{\JournalTitle{Optics Letters}}} \textbf{\bibinfo{volume}{47}},
  \bibinfo{pages}{782--785} (\bibinfo{year}{2022}).

\bibitem{li2023scalable}
\bibinfo{author}{Li, R.-Q.} \emph{et~al.}
\newblock \bibinfo{journal}{\bibinfo{title}{Scalable wavelength-multiplexing
  photonic reservoir computing}}.
\newblock {\emph{\JournalTitle{APL Machine Learning}}}
  \textbf{\bibinfo{volume}{1}} (\bibinfo{year}{2023}).

\bibitem{castro2024multi}
\bibinfo{author}{Castro, B. J.~G.}, \bibinfo{author}{Peucheret, C.},
  \bibinfo{author}{Zibar, D.} \& \bibinfo{author}{Da~Ros, F.}
\newblock \bibinfo{title}{Multi-task wavelength-multiplexed reservoir computing
  using a silicon microring resonator}.
\newblock In \emph{\bibinfo{booktitle}{2024 international joint conference on
  neural networks (IJCNN)}}, \bibinfo{pages}{1--7}
  (\bibinfo{organization}{IEEE}, \bibinfo{year}{2024}).

\bibitem{aadhi2025scalable}
\bibinfo{author}{Aadhi, A.} \emph{et~al.}
\newblock \bibinfo{journal}{\bibinfo{title}{Scalable photonic reservoir
  computing for parallel machine learning tasks}}.
\newblock {\emph{\JournalTitle{Nature Communications}}}
  \textbf{\bibinfo{volume}{17}}, \bibinfo{pages}{1225} (\bibinfo{year}{2025}).

\bibitem{fang2023bidynamical}
\bibinfo{author}{Fang, N.}, \bibinfo{author}{Qian, R.} \&
  \bibinfo{author}{Wang, S.}
\newblock \bibinfo{journal}{\bibinfo{title}{Bidynamical all-optical reservoir
  computing for parallel task processing}}.
\newblock {\emph{\JournalTitle{Optics Express}}} \textbf{\bibinfo{volume}{31}},
  \bibinfo{pages}{35377--35386} (\bibinfo{year}{2023}).

\bibitem{cheng2024photonic}
\bibinfo{author}{Cheng, Y.} \emph{et~al.}
\newblock \bibinfo{journal}{\bibinfo{title}{Photonic neuromorphic architecture
  for tens-of-task lifelong learning}}.
\newblock {\emph{\JournalTitle{Light: Science \& Applications}}}
  \textbf{\bibinfo{volume}{13}}, \bibinfo{pages}{56} (\bibinfo{year}{2024}).

\bibitem{liu2026photonic}
\bibinfo{author}{Liu, W.} \emph{et~al.}
\newblock \bibinfo{journal}{\bibinfo{title}{Photonic mixture-of-experts for
  scalable multi-task on-chip optical neural networks}}.
\newblock {\emph{\JournalTitle{Nature Communications}}}
  (\bibinfo{year}{2026}).

\bibitem{he2026orbital}
\bibinfo{author}{He, C.} \emph{et~al.}
\newblock \bibinfo{journal}{\bibinfo{title}{Orbital angular momentum
  multiplexing diffractive neural networks for high-capacity optical
  inference}}.
\newblock {\emph{\JournalTitle{Nature Photonics}}} \bibinfo{pages}{1--9}
  (\bibinfo{year}{2026}).

\bibitem{porte2021complete}
\bibinfo{author}{Porte, X.} \emph{et~al.}
\newblock \bibinfo{journal}{\bibinfo{title}{A complete, parallel and autonomous
  photonic neural network in a semiconductor multimode laser}}.
\newblock {\emph{\JournalTitle{Journal of Physics: Photonics}}}
  \textbf{\bibinfo{volume}{3}}, \bibinfo{pages}{024017} (\bibinfo{year}{2021}).

\bibitem{sunada_using_2020}
\bibinfo{author}{Sunada, S.}, \bibinfo{author}{Kanno, K.} \&
  \bibinfo{author}{Uchida, A.}
\newblock \bibinfo{journal}{\bibinfo{title}{Using multidimensional speckle
  dynamics for high-speed, large-scale, parallel photonic computing}}.
\newblock {\emph{\JournalTitle{Optics Express}}} \textbf{\bibinfo{volume}{28}},
  \bibinfo{pages}{30349--30361}, \doiprefix\url{10.1364/OE.399495}
  (\bibinfo{year}{2020}).
\newblock \bibinfo{note}{Publisher: Optica Publishing Group}.

\bibitem{rafayelyan_large-scale_2020}
\bibinfo{author}{Rafayelyan, M.}
\newblock \bibinfo{journal}{\bibinfo{title}{Large-{Scale} {Optical} {Reservoir}
  {Computing} for {Spatiotemporal} {Chaotic} {Systems} {Prediction}}}.
\newblock {\emph{\JournalTitle{Physical Review X}}}
  \textbf{\bibinfo{volume}{10}}, \doiprefix\url{10.1103/PhysRevX.10.041037}
  (\bibinfo{year}{2020}).

\bibitem{ding2023spatial}
\bibinfo{author}{Ding, C.} \emph{et~al.}
\newblock \bibinfo{journal}{\bibinfo{title}{Spatial full degree-of-freedom
  scattered optical field modulation}}.
\newblock {\emph{\JournalTitle{Laser \& Photonics Reviews}}}
  \textbf{\bibinfo{volume}{17}}, \bibinfo{pages}{2300104}
  (\bibinfo{year}{2023}).

\bibitem{xia2024nonlinear}
\bibinfo{author}{Xia, F.} \emph{et~al.}
\newblock \bibinfo{journal}{\bibinfo{title}{Nonlinear optical encoding enabled
  by recurrent linear scattering}}.
\newblock {\emph{\JournalTitle{Nature Photonics}}}
  \textbf{\bibinfo{volume}{18}}, \bibinfo{pages}{1067--1075}
  (\bibinfo{year}{2024}).

\bibitem{pan2024non}
\bibinfo{author}{Pan, T.} \emph{et~al.}
\newblock \bibinfo{journal}{\bibinfo{title}{Non-orthogonal optical multiplexing
  empowered by deep learning}}.
\newblock {\emph{\JournalTitle{Nature Communications}}}
  \textbf{\bibinfo{volume}{15}}, \bibinfo{pages}{1580} (\bibinfo{year}{2024}).

\bibitem{jaeger_harnessing_2004}
\bibinfo{author}{Jaeger, H.} \& \bibinfo{author}{Haas, H.}
\newblock \bibinfo{journal}{\bibinfo{title}{Harnessing {Nonlinearity}:
  {Predicting} {Chaotic} {Systems} and {Saving} {Energy} in {Wireless}
  {Communication}}}.
\newblock {\emph{\JournalTitle{Science}}} \textbf{\bibinfo{volume}{304}},
  \bibinfo{pages}{78--80}, \doiprefix\url{10.1126/science.1091277}
  (\bibinfo{year}{2004}).
\newblock \bibinfo{note}{Publisher: American Association for the Advancement of
  Science}.

\bibitem{maass_real-time_2002}
\bibinfo{author}{Maass, W.}, \bibinfo{author}{Natschläger, T.} \&
  \bibinfo{author}{Markram, H.}
\newblock \bibinfo{journal}{\bibinfo{title}{Real-{Time} {Computing} {Without}
  {Stable} {States}: {A} {New} {Framework} for {Neural} {Computation} {Based}
  on {Perturbations}}}.
\newblock {\emph{\JournalTitle{Neural Computation}}}
  \textbf{\bibinfo{volume}{14}}, \bibinfo{pages}{2531--2560},
  \doiprefix\url{10.1162/089976602760407955} (\bibinfo{year}{2002}).

\bibitem{tanaka_recent_2019}
\bibinfo{author}{Tanaka, G.} \emph{et~al.}
\newblock \bibinfo{journal}{\bibinfo{title}{Recent advances in physical
  reservoir computing: {A} review}}.
\newblock {\emph{\JournalTitle{Neural Networks}}}
  \textbf{\bibinfo{volume}{115}}, \bibinfo{pages}{100--123},
  \doiprefix\url{10.1016/j.neunet.2019.03.005} (\bibinfo{year}{2019}).

\bibitem{yan2024emerging}
\bibinfo{author}{Yan, M.} \emph{et~al.}
\newblock \bibinfo{journal}{\bibinfo{title}{Emerging opportunities and
  challenges for the future of reservoir computing}}.
\newblock {\emph{\JournalTitle{Nature Communications}}}
  \textbf{\bibinfo{volume}{15}}, \bibinfo{pages}{2056} (\bibinfo{year}{2024}).

\bibitem{vandoorne_experimental_2014}
\bibinfo{author}{Vandoorne, K.} \emph{et~al.}
\newblock \bibinfo{journal}{\bibinfo{title}{Experimental demonstration of
  reservoir computing on a silicon photonics chip}}.
\newblock {\emph{\JournalTitle{Nature Communications}}}
  \textbf{\bibinfo{volume}{5}}, \bibinfo{pages}{3541},
  \doiprefix\url{10.1038/ncomms4541} (\bibinfo{year}{2014}).
\newblock \bibinfo{note}{Publisher: Nature Publishing Group}.

\bibitem{brunner2013parallel}
\bibinfo{author}{Brunner, D.}, \bibinfo{author}{Soriano, M.~C.},
  \bibinfo{author}{Mirasso, C.~R.} \& \bibinfo{author}{Fischer, I.}
\newblock \bibinfo{journal}{\bibinfo{title}{Parallel photonic information
  processing at gigabyte per second data rates using transient states}}.
\newblock {\emph{\JournalTitle{Nature communications}}}
  \textbf{\bibinfo{volume}{4}}, \bibinfo{pages}{1364} (\bibinfo{year}{2013}).

\bibitem{larger2017high}
\bibinfo{author}{Larger, L.} \emph{et~al.}
\newblock \bibinfo{journal}{\bibinfo{title}{High-speed photonic reservoir
  computing using a time-delay-based architecture: Million words per second
  classification}}.
\newblock {\emph{\JournalTitle{Physical Review X}}}
  \textbf{\bibinfo{volume}{7}}, \bibinfo{pages}{011015} (\bibinfo{year}{2017}).

\bibitem{dong2019optical}
\bibinfo{author}{Dong, J.}, \bibinfo{author}{Rafayelyan, M.},
  \bibinfo{author}{Krzakala, F.} \& \bibinfo{author}{Gigan, S.}
\newblock \bibinfo{journal}{\bibinfo{title}{Optical reservoir computing using
  multiple light scattering for chaotic systems prediction}}.
\newblock {\emph{\JournalTitle{IEEE Journal of Selected Topics in Quantum
  Electronics}}} \textbf{\bibinfo{volume}{26}}, \bibinfo{pages}{1--12}
  (\bibinfo{year}{2019}).

\bibitem{lecun1998gradient}
\bibinfo{author}{LeCun, Y.}, \bibinfo{author}{Bottou, L.},
  \bibinfo{author}{Bengio, Y.} \& \bibinfo{author}{Haffner, P.}
\newblock \bibinfo{journal}{\bibinfo{title}{Gradient-based learning applied to
  document recognition}}.
\newblock {\emph{\JournalTitle{Proceedings of the IEEE}}}
  \textbf{\bibinfo{volume}{86}}, \bibinfo{pages}{2278--2324}
  (\bibinfo{year}{1998}).

\bibitem{xiao2017fashion}
\bibinfo{author}{Xiao, H.}, \bibinfo{author}{Rasul, K.} \&
  \bibinfo{author}{Vollgraf, R.}
\newblock \bibinfo{journal}{\bibinfo{title}{Fashion-mnist: a novel image
  dataset for benchmarking machine learning algorithms}}.
\newblock {\emph{\JournalTitle{arXiv preprint arXiv:1708.07747}}}
  (\bibinfo{year}{2017}).

\bibitem{clanuwat2018deep}
\bibinfo{author}{Clanuwat, T.} \emph{et~al.}
\newblock \bibinfo{journal}{\bibinfo{title}{Deep learning for classical
  japanese literature}}.
\newblock {\emph{\JournalTitle{arXiv preprint arXiv:1812.01718}}}
  (\bibinfo{year}{2018}).

\bibitem{signlanguagemnist}
\bibinfo{author}{{DataMunge}}.
\newblock \bibinfo{title}{Sign language mnist}.
\newblock
  \bibinfo{howpublished}{\url{https://www.kaggle.com/datamunge/sign-language-mnist}}
  (\bibinfo{year}{2017}).
\newblock \bibinfo{note}{24-class American Sign Language alphabet image
  dataset; letters J and Z are excluded because they require motion}.

\bibitem{ding2024optoelectronic}
\bibinfo{author}{Ding, C.} \emph{et~al.}
\newblock \bibinfo{journal}{\bibinfo{title}{Optoelectronic reservoir computing
  based on complex-value encoding}}.
\newblock {\emph{\JournalTitle{Advanced Photonics Nexus}}}
  \textbf{\bibinfo{volume}{3}}, \bibinfo{pages}{066006--066006}
  (\bibinfo{year}{2024}).

\bibitem{iqbal2026deep}
\bibinfo{author}{Iqbal, M.~W.}, \bibinfo{author}{Alassir, M.},
  \bibinfo{author}{Marsal, N.} \& \bibinfo{author}{Rontani, D.}
\newblock \bibinfo{journal}{\bibinfo{title}{Deep binarized photonic reservoir
  computing for ultrafast multimedia signal processing}}.
\newblock {\emph{\JournalTitle{Scientific Reports}}}  (\bibinfo{year}{2026}).

\bibitem{duport2016virtualization}
\bibinfo{author}{Duport, F.}, \bibinfo{author}{Smerieri, A.},
  \bibinfo{author}{Akrout, A.}, \bibinfo{author}{Haelterman, M.} \&
  \bibinfo{author}{Massar, S.}
\newblock \bibinfo{journal}{\bibinfo{title}{Virtualization of a photonic
  reservoir computer}}.
\newblock {\emph{\JournalTitle{Journal of lightwave technology}}}
  \textbf{\bibinfo{volume}{34}}, \bibinfo{pages}{2085--2091}
  (\bibinfo{year}{2016}).

\bibitem{nakajima2021scalable}
\bibinfo{author}{Nakajima, M.}, \bibinfo{author}{Tanaka, K.} \&
  \bibinfo{author}{Hashimoto, T.}
\newblock \bibinfo{journal}{\bibinfo{title}{Scalable reservoir computing on
  coherent linear photonic processor}}.
\newblock {\emph{\JournalTitle{Communications Physics}}}
  \textbf{\bibinfo{volume}{4}}, \bibinfo{pages}{20} (\bibinfo{year}{2021}).

\bibitem{jaeger2001echo}
\bibinfo{author}{Jaeger, H.}
\newblock \bibinfo{journal}{\bibinfo{title}{The “echo state” approach to
  analysing and training recurrent neural networks-with an erratum note}}.
\newblock {\emph{\JournalTitle{Bonn, Germany: German national research center
  for information technology gmd technical report}}}
  \textbf{\bibinfo{volume}{148}}, \bibinfo{pages}{13} (\bibinfo{year}{2001}).

\bibitem{dalal2005histograms}
\bibinfo{author}{Dalal, N.} \& \bibinfo{author}{Triggs, B.}
\newblock \bibinfo{title}{Histograms of oriented gradients for human
  detection}.
\newblock In \emph{\bibinfo{booktitle}{2005 IEEE computer society conference on
  computer vision and pattern recognition (CVPR'05)}},
  vol.~\bibinfo{volume}{1}, \bibinfo{pages}{886--893}
  (\bibinfo{organization}{Ieee}, \bibinfo{year}{2005}).

\end{thebibliography}
	
\end{document}